\documentclass[prl,twocolumn,letterpaper, superscriptaddress,longbibliography]{revtex4-1}
\usepackage{graphicx}
\usepackage{dcolumn}
\usepackage{bm}
\usepackage{color}
\usepackage{tabularx}
\usepackage{array}

\usepackage[utf8]{inputenc}
\usepackage[T1]{fontenc}
\usepackage{color,soul}
\usepackage{tabularx}
\usepackage{amsmath}

\makeatother
\begin{document}
\title{Cavity-enhanced optical spectroscopy of magnon dynamic in YIG-film-based Fabry-Pérot cavities}

\author{Junming Wu}
\thanks{These authors contributed equally.}
\affiliation{Department of Physics and Astronomy, University of North Carolina at Chapel Hill, Chapel Hill, NC 27599, USA}

\author{Maximo DiPreta}
\thanks{These authors contributed equally.}
\affiliation{Materials Science Division, Argonne National Laboratory, Argonne, IL 60439, USA}

\author{Nathaniel Atticus Irwin}
\affiliation{Department of Materials Science and Engineering, The Grainger College of Engineering, University of Illinois Urbana-Champaign, Urbana, Illinois 61801, USA}

\author{Bo-Rung Chen}
\affiliation{Department of Materials Science and Engineering, The Grainger College of Engineering, University of Illinois Urbana-Champaign, Urbana, Illinois 61801, USA}

\author{Zhixin Zhang}
\affiliation{Department of Materials Science and Engineering, The Grainger College of Engineering, University of Illinois Urbana-Champaign, Urbana, Illinois 61801, USA}
\affiliation{Materials Research Laboratory, The Grainger College of Engineering, University of Illinois Urbana-Champaign, Urbana, Illinois 61801, USA}

\author{Shihao Zhou}
\affiliation{Department of Physics and Astronomy, University of North Carolina at Chapel Hill, Chapel Hill, NC 27599, USA}

\author{Andrew Christy}
\affiliation{Department of Physics and Astronomy, University of North Carolina at Chapel Hill, Chapel Hill, NC 27599, USA}
\affiliation{Department of Chemistry, University of North Carolina at Chapel Hill, Chapel Hill, NC 27599, USA}

\author{Yin Lyu}
\affiliation{Department of Physics and Astronomy, University of North Carolina at Chapel Hill, Chapel Hill, NC 27599, USA}
\affiliation{Department of Applied Physical Sciences, University of North Carolina at Chapel Hill, Chapel Hill, NC, 27599, USA}

\author{Brandon M. Stone}
\affiliation{X-Ray Science Division, Argonne National Laboratory, Argonne, IL 60439, USA}

\author{Frank Tsui}
\affiliation{Department of Physics and Astronomy, University of North Carolina at Chapel Hill, Chapel Hill, NC 27599, USA}

\author{Rene Lopez}
\affiliation{Department of Physics and Astronomy, University of North Carolina at Chapel Hill, Chapel Hill, NC 27599, USA}

\author{James F. Cahoon}
\affiliation{Department of Chemistry, University of North Carolina at Chapel Hill, Chapel Hill, NC 27599, USA}

\author{Axel Hoffmann}
\affiliation{Department of Materials Science and Engineering, The Grainger College of Engineering, University of Illinois Urbana-Champaign, Urbana, Illinois 61801, USA}
\affiliation{Materials Research Laboratory, The Grainger College of Engineering, University of Illinois Urbana-Champaign, Urbana, Illinois 61801, USA}

\author{Christopher P. Anderson}
\affiliation{Department of Materials Science and Engineering, University of Illinois at Urbana Champaign, Illinois, USA}

\author{Valentine Novosad}
\affiliation{Materials Science Division, Argonne National Laboratory, Argonne, IL 60439, USA}
\affiliation{Institute of Multidisciplinary Research for Advanced Materials, Tohoku University, 2-1-1 Katahira, Aoba-ku, Sendai, 980-8577, Japan}

\author{Wei Zhang}
\email{zhwei@unc.edu}
\affiliation{Department of Physics and Astronomy, University of North Carolina at Chapel Hill, Chapel Hill, NC 27599, USA}

\author{Yi Li}
\email{yili@anl.gov}
\affiliation{Materials Science Division, Argonne National Laboratory, Argonne, IL 60439, USA}

\begin{abstract}


Cavity optomagnonics has emerged as a promising platform for coherent microwave-to-optical transduction through magneto-optical interactions in magnetic materials. Here, we demonstrate cavity-enhanced stroboscopic optical spectroscopy of magnon dynamic in an optical Fabry–Pérot cavity formed by epitaxial yttrium iron garnet films grown on a gadolinium gallium garnet substrate with two gold mirrors grown on the top and bottom sides. By tuning the optical wavelength to the cavity resonances, we observe cavity-enhanced dynamical modulation of the light polarization induced by microwave-driven magnon excitations in YIG, whose resonance frequency is tunable by an external magnetic field. Furthermore, we demonstrate an alternating frequency splitting between the cavity resonances of two orthogonal optical polarizations, with a maximum splitting of approximately 5 GHz, potentially enabling frequency matching to the magnon resonance. These results establish a thin-film-based platform for exploring cavity optomagnonics and bring new opportunities toward tunable microwave-to-optical transduction.


\end{abstract}

\flushbottom
\maketitle

\thispagestyle{empty}

\section{Introduction}

Magnonics provides a solid-state platform for high-frequency coherent information technologies in which magnons, the collective excitations of magnetization, are used to carry and process information at microwave frequencies \cite{flebus2024,chumak2022advances}. In particular, magnons can be coherently coupled to many other types of excitations, such as microwave\cite{HueblPRL14,tabuchi2014hybridizing,zhang2014strongly,BaiPRL15}, phonons \cite{ZhangSciAdv16,li2021advances}, optical photons\cite{osada2016cavity,zhang2016optomagnonic,haigh2016triple}, excitons \cite{bae2022exciton}, and other magnons \cite{zhang2026perspective}, giving rise to the emerging field of hybrid magnonics. These hybrid systems offer opportunities for coherent energy transduction and hold promise for applications in quantum information science \cite{TabuchiScience15,LachanceScience2020,XuPRL23,RaniPRApplied25,lachance2019hybrid,li2020hybrid,awschalom2021quantum,yuan2022quantum,rameshti2022cavity}.

Among various hybrid magnonic platforms, cavity optomagnonics, which exploits the coupling between microwave-frequency magnon excitations and optical photons, has attracted increasing attention due to its potential for microwave-to-optical quantum transduction, complementary to existing optoelectronic and optomechanical approaches \cite{han2021microwave,caleffi2025quantum,Sekinenpj26}. In cavity optomagnonics, the magneto-optical (MO) coupling is primarily mediated by the Faraday effect, where the linear light polarization rotates proportionally to the magnetization component along the light propagation direction. This effect provides an efficient mechanism for modulating optical polarization through magnetization dynamics. To further enhance the interaction strength, the magnetic material needs to be embedded in an optical cavity. Among various magnetic materials, yttrium iron garnet (YIG) is the most widely used platform \cite{zhang2023review} owing to its exceptionally low magnetic damping at microwave frequencies and low optical absorption in the telecom wavelength band, making it attractive for optical communication and quantum transduction. Various optical cavity architectures have been implemented using YIG, with examples of whispering gallery mode (WGM) resonators \cite{osada2016cavity,zhang2016optomagnonic,haigh2016triple,osada2018brillouin}, waveguide-based Fabry-Pérot cavities \cite{zhu2020waveguide,ZhuPRApplied22}, free-space Fabry-Pérot cavities \cite{WuLPR24}, and planar Fabry-Pérot cavities \cite{haigh2020subpicoliter,HaighPRL21}. Among these architectures, planar Fabry–Pérot cavities, formed by placing two reflecting mirrors on opposite sides of a YIG film \cite{pantazopoulos2019tailoring,pantazopoulos2020planar}, offer several advantages, such as small mode volume along the film-thickness direction, straightforward fabrication and chip integration, and compatibility with high-reflectivity, low-loss mirrors such as distributed Bragg reflectors (DBRs) \cite{haigh2016triple}. Recent works by Haigh, et al. \cite{haigh2020subpicoliter,HaighPRL21} demonstrated planar Fabry-Pérot microcavities based on smart-cut prepared YIG/GGG films sandwiched between two DBR mirrors, achieving an ultrasmall optical mode volume of 100 $\mu$m$^3$ and demonstrating magnon-mediated cross-polarizd light scattering. Another notable development is the demonstration of YIG-based photonic crystal nanobeam cavities fabricated by focused-ion beam milling \cite{RashediPRApplied25}, which provides even smaller mode volume and thus offering opportunities for enhanced light-matter interaction.

In this work, we demonstrate an optical cavity system based on epitaxial YIG films grown on gadolinium gallium garnet (GGG) substrates for exploring cavity optomagnonics. By depositing gold mirrors on the two opposite sides of a YIG/GGG sample, we construct a Fabry-Pérot cavity with an optical quality factor of 15,000, enabled by the naturally polished and parallel surfaces of the sample. To investigate the MO interaction between microwave-drive magnon excitations and optical photons, we perform heterodyne stroboscopic-probe measurements in the infrared wavelength band around 1550 nm wavelength \cite{osada2016cavity,zhang2016optomagnonic,haigh2016triple,osada2018brillouin,wu2025microwave}. This technique provides high spectral resolution for optomagnonic measurements, complementing previously demonstrated capabilities in phase- \cite{li2019simultaneous,xiong2020probing,xiong2022tunable}, spatial- \cite{xiong2024phase,wu2025edge}, and time-resolved measurements \cite{zhou2025magneto}. By tuning the probe wavelength to the optical resonances of the YIG/GGG Fabry-Pérot cavity, we observe cavity-enhanced MO effect. Furthermore, by varying the orientation of the incident light polarization, we observe an periodic alternation in the frequency difference between the transverse-electric (TE) and transverse-magnetic (TM) cavity modes, with the splitting varying between -5 GHz and +5 GHz as a function of the optical mode number $N$. Our results establish a thin-film-based cavity optomagnonic platform featuring cavity-enhanced MO interaction and a tunable TE-TM mode frequency difference, which brings up new opportunities for implementing triple-resonance-enhanced microwave-to-optical transduction through polarization-selective magnon-mediated scattering.



\begin{figure}[htb]
 \centering
 \includegraphics[width=3.0 in]{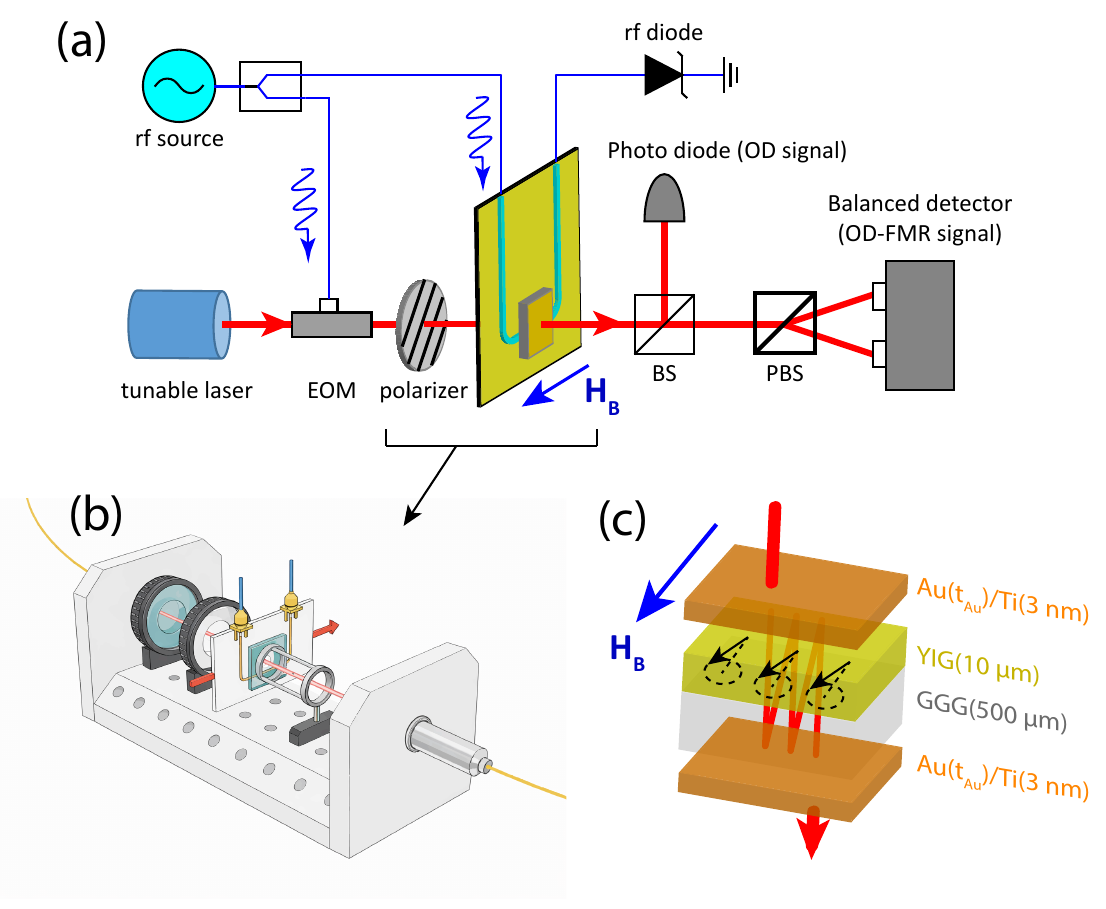}
 \caption{(a) Illustration of the stroboscopic cavity optomagnonic measurements. The upper row corresponds to the microwave path (blue) and the lower row corresponds to the optical path (red). The Photo detector and balanced detector yield the optical resonance (OD) and optically-detected ferromagnetic resonance (OD-FMR) signals, respectively. (b) Free-space optical components for light incidence to the YIG/GGG-based Fabry-Pérot optical cavity and polarization control. (c) Schematic of the YIG/GGG-based Fabry-Pérot optical cavity with Au mirrors and the thickness $t_\textrm{Au} = 10$ nm, and 25 nm.}
 \label{Fig_scheme}
\end{figure}

\section{Experiments}

\begin{figure*}[htb]
 \centering
 \includegraphics[width=6.6 in]{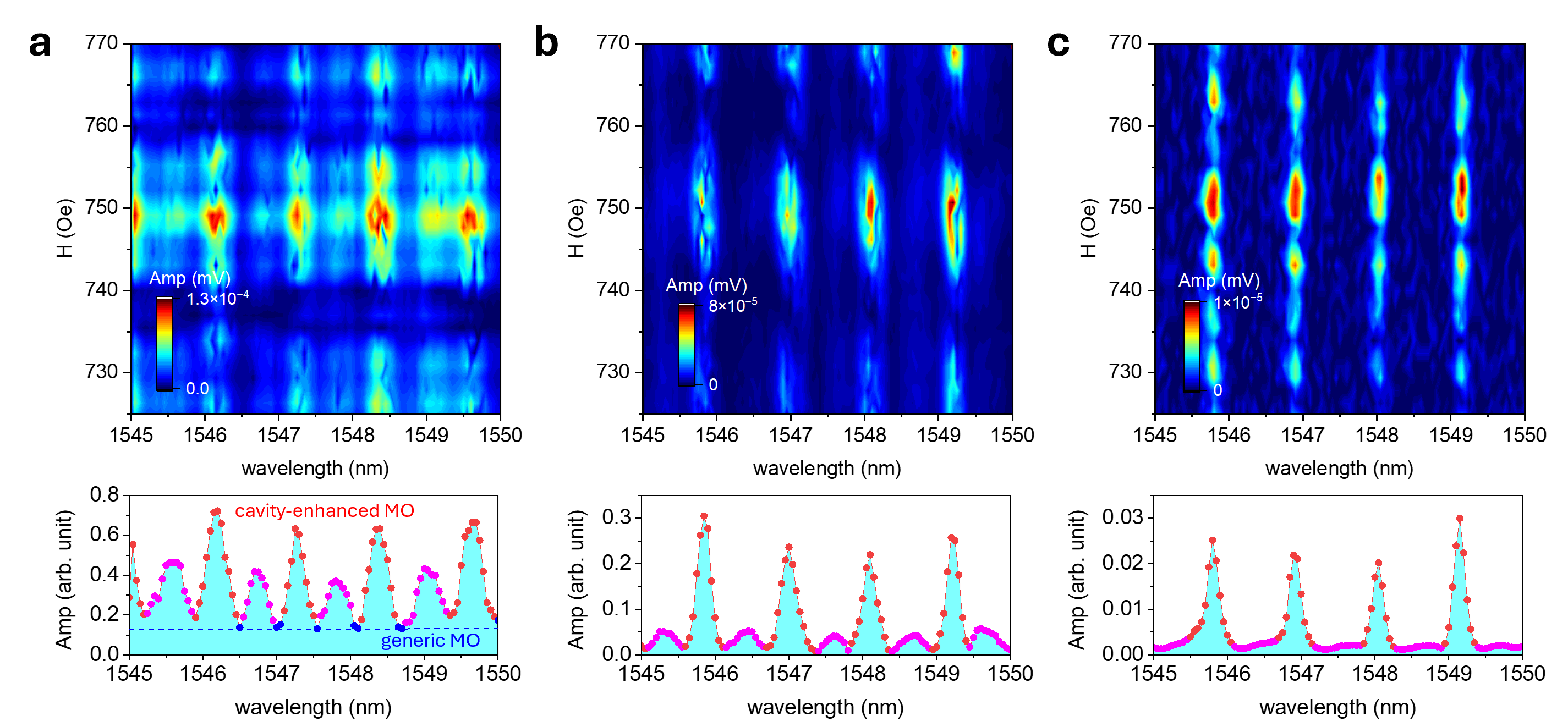}
 \caption{(a-c) Strobe-light wavelength dependence of the FMR spectrum at a microwave drive $f_\mathrm{d}$ = 4 GHz (top), and the corresponding OR spectrum (bottom), for different Au mirror thicknesses, $t_\mathrm{Au} =$ (a) 0, (b) 10 nm, (c) 25 nm. }
 \label{Fig_4G}
\end{figure*}

The schematic of the strobescopic detection setup \cite{yoon2016phase,xiong2020probing,xiong2022tunable,christy2025tuning} is shown in Figure \ref{Fig_scheme}(a). The optical path is based on fiber-optic systems connecting the laser to the electric-optic modulator (EOM), with the optical signal subsequently converted to free space for the polarization control, sample illumination, and detection using a beam splitter (BS) and a polarized beam splitter (PBS). The PBS separates the $s$- and $p$-polarized light, which are directed to a balanced photodetector for differential detection. The resulting signal provides the primary optically detected ferromagnetic resonance responses as it probes polarization rotation from the Faraday effect in the cavity

The microwave path starts from a microwave synthesizer, whose output is split into two lines. One line is connected to a coplanar waveguide (CPW) with an optical through-hole for light transmission. The microwave signal drives the magnon resonance in the YIG film. The CPW is controlled by a micropositioner and is placed in close proximity to the sample surface, following the previously established flip-chip measurement geometry \cite{xiong2020probing,xiong2022tunable,christy2025tuning}. The second microwave line is sent to the amplitude EOM to modulate the laser intensity and generate the stroboscopic optical probe, which will be demodulated by the magnon dynamics in the YIG film due to the MO effect.

We use a tunable continuous-wave (cw) laser (CoBrite DX2 from ID Photonics) operating in the telecom C band. All free-space optical components can be conveniently integrated into a fiber bench placed inside an electromagnet [Fig. \ref{Fig_scheme}(b)]. The modulated laser light enters the fiber bench, passes through a polarizer, a half-$\lambda$ waveplate, and the sample, and then exits the fiber-bench for subsequent polarization analysis.

The YIG-based Fabry-Pérot optical cavity is constructed using epitaxial, double-side-polished YIG(11 $\mu$m)/GGG(500 $\mu$m) samples. Metallic mirrors of Ti(3 nm)/Au($t_\textrm{Au}$) are deposited on both sides of the sample by thermal evaporation, with two different Au thicknesses investigated: $t_\textrm{Au} = 10$ nm, and 25 nm, as illustrated in Fig. \ref{Fig_scheme}(c). These Au mirrors offer broad-band optical reflectivity, straightforward fabrication, and a sufficiently high optical quality factor \cite{yakubovsky2017optical} for demonstrating cavity-enhanced MO effects.



\section{Results and Discussions}

\subsection{Cavity-enhanced dynamic magneto-optical effects}

The main dynamic signal of the cavity optomagnonic system is the optically-detected ferromagnetic resonance (OD-FMR), which is measured by the balanced detector as shown in Fig. \ref{Fig_scheme}(a). When the microwave excitations drives the magnetization dynamics in the YIG film, the dynamic component of magnetization along the light propagation direction (normal to the film plane) induces an oscillating Faraday rotation of the optical polarization \cite{onbasli2016optical} at the microwave frequency $f_\textrm{d}$. This polarization modulation is converted to a dynamic voltage at the balanced detector using the PBS, with the dc component balanced by adjusting the polarizer orientation that the $s$ and $p$ components completely cancel out. In addition, the same microwave signal is applied to the EOM to demodulate the optical intensity, providing a stroboscopic readout of the dynamical magneto-optical response. A frequency offset of 100 kHz is introduced into the EOM modulation signal relative to the microwave drive frequency $f_\textrm{d}$, generating a heterodyne signal at the balanced detector. The resulting OD-FMR signal is then detected using a lock-in amplifier.

Our experimental setup also enables simultaneously measurement of the optical resonance (OR) of the Fabry-Pérot cavity. The transmitted optical signal collected by the first BS is directed to a photodiode for this purpose. This measurement allows us to monitor the cavity response without changing the laser spot position on the sample, thereby providing an \textit{in situ} characterization of the optical cavity during OD-FMR measurements. We note that the OR signal is insensitive to the biasing magnetic field and microwave drive, because the dynamically induced Faraday modulation is several orders of magnitude weaker than the transmitted optical intensity. Throughout the work, the OR signals are measured at a high magnetic field of $H=1000$ Oe for magnetization saturation. However, the OR response can depend on the incident light polarization orientation, where the polarization-dependent birefringence is common in optical waveguides. This will be discussed later.

In Figures \ref{Fig_4G}(a-c), in the top panel, we show the OD-FMR spectra as a function of laser wavelength ($x$-axis) and magnetic field ($y$-axis) for three different YIG/GGG Fabry-Pérot optical cavities, as (a) without Ti/Au mirrors, (b) with $t_\mathrm{Au} = 10$ nm, and (c) with $t_\mathrm{Au} = 25$ nm. The microwave drive frequency is set as $f_\mathrm{d}$ = 4 GHz. The corresponding OR spectra are shown in the lower panel. The first feature is that, by sweeping the laser wavelength, periodic resonant enhancement of the OD-FMR signal is observed. This corresponds to the optical resonance of the Fabry-Pérot cavity, with a free spectral range (FSR) which is determined by the traveling distance of light across the thickness direction. For the YIG/GGG sample with $t_\mathrm{YIG}=11$ $\mu$m and $t_\mathrm{GGG}=500$ $\mu$m, and taking the index of refraction as $n_\mathrm{YIG}=2.19$ and $n_\mathrm{GGG}=1.94$ and the speed of light as $c=3\times 10^8$ m/s, the FSR can be calculated as $c/2(n_\mathrm{YIG}t_\mathrm{YIG}+n_\mathrm{GGG}t_\mathrm{GGG})=150.8$ GHz, or a wavelength period of $\Delta\lambda \approx \mathrm{FSR}\times\lambda^2/c=
1.21$ nm around 1550 nm incident light wavelength. Experimentally we found $\Delta\lambda = 1.13$ nm for all the three samples, which is in reasonable agreement with the calculation.

The second notable feature is the clear enhancement of the OD-FMR signal at magnetic resonance as the magnetic field is swept. The strongest peak occurs around $H = 750$ Oe, corresponding to the Kittel mode of the YIG film at 4 GHz. In addition, multiple resonance modes are observed at different magnetic fields. These modes are attributed to higher-order spin-wave modes, which are primarily excited by the spatially nonuniform microwave magnetic field generated by the wide stripline. This can be improved by designing an antenna or a microwave cavity for selective coupling to the Kittel mode \cite{li2022coherent}.

We compare the OR spectra measured from the three different samples. For the pristine YIG/GGG sample without Au mirrors [Fig. \ref{Fig_4G}(a)], the OR spectrum exhibits two sub-groups of periodic resonance peaks, forming interleaved, equally-spaced mode ladders with different amplitudes. Both groups have the same FSR of $\Delta\lambda=1.21$ nm, with a relative offset close to $\Delta\lambda/2$. These two sets of peaks arise from optical reflections at the YIG/GGG and YIG/air interfaces. In particular, because $n_\mathrm{YIG}>n_\mathrm{GGG}>n_\mathrm{air}=1$, the reflected light at the YIG/GGG and YIG/air interfaces will have a phase difference of $\pi$, leading to different boundary conditions between the standing wave in air/YIG/GGG/air and the standing wave in YIG/GGG/air and thus a peak position shift of half a FSR spacing ($\Delta\lambda/2$). After depositing Au mirrors on both sides, the Au/YIG/GGG/Au cavity peaks become sharper because the Au mirror has better reflection, while the YIG/GGG/Au cavity peaks decrease in amplitude as compared with the Au/YIG/GGG/Au cavity peaks [Fig. \ref{Fig_4G}(b), $t_\mathrm{Au} = 10$ nm], and eventually disappear [Fig. \ref{Fig_4G}(c), $t_\mathrm{Au} = 25$ nm]. For $t_\mathrm{Au} = 0$, 10 nm, and 25 nm, the measured linewidths are 0.33 nm, 0.25 nm and 0.10 nm, corresponding to a finesse of 3.7, 4.8 and 12.1, respectively.

\begin{figure}[htb]
 \centering
 \includegraphics[width=3.0 in]{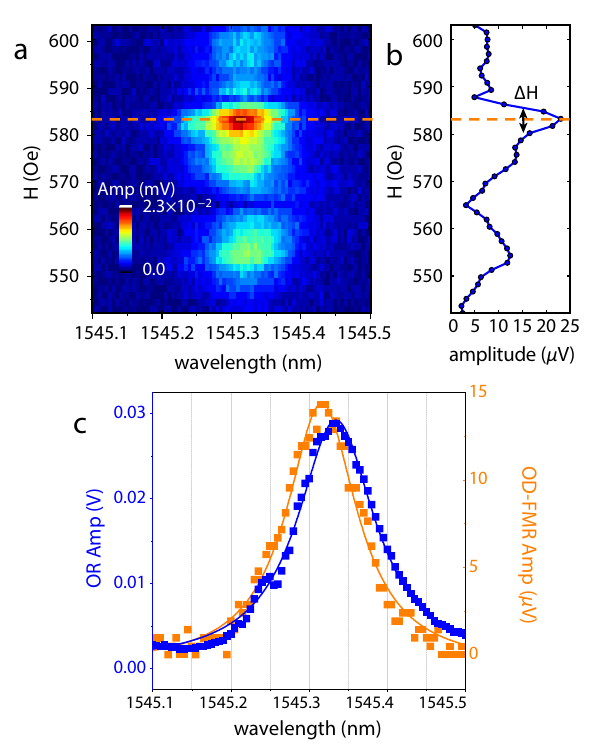}
 \caption{(a) OD-FMR signals of the Au(25 nm)/Ti/YIG/GGG/Ti/Au(25 nm) Fabry–Pérot cavity at $f_\textrm{d} = 3.4$ GHz, focusing on the optical resonance peak around 1545.32 nm. (b) OD-FMR peak amplitude for each magnetic field, extracted from (a). The orange horizontal lines in (a) and (b) mark the Kittel mode resonance field at $H=583$ Oe. The arrow in (b) labels the linewidth of magnetic resonance for the Kittel mode. (c) Overlaid OR and OD-FMR spectra taken at $H=583$ Oe. Note that the OR signal is insensitive to $H$.}
 \label{Fig_OR}
\end{figure}

\subsection{Magnon and optical spectra of OD-FMR signals}

Next, we focus on the Au/YIG/GGG/Au Fabry-Pérot cavity sample with $t_\textrm{Au} = 25$ nm. Fig. \ref{Fig_OR}(a) shows a fine scan of an OD-FMR resonance signals at the optical resonance near 1545.32 nm. The microwave drive frequency is set to a slightly different value, $f_\textrm{d} = 3.4$ GHz, to demonstrate the robustness of the OD-FMR response. The strongest OD-FMR signal occurs at $H=583$ Oe (orange horizontal line), corresponding to the Kittel magnon mode of the YIG film at 3.4 GHz. The magnon and optical spectra of the OD-FMR signal are shown in Figs. \ref{Fig_OR}(b) and (c), respectively. In Fig. \ref{Fig_OR}(b) we shows the extracted peak amplitude using a fitting approach: For each magnetic field, we take the entire wavelength scanned resonance trace, fit the trace to a Lorentzian peak, and plot the extracted peak amplitude as a function of $H$. For the Kittel mode as marked by the orange line, the full-width-half-maximum (FWHM) field linewidth is $\Delta H=5$ Oe, which is a reasonable value for thick YIG film. In Fig. \ref{Fig_OR}(c) we directly plot the OD-FMR signal as a function of wavelength at $H=583$ Oe (orange trace) and a FWHM linewidth of 0.1 nm is achieved, corresponding to a quality factor of around 15,000 and a finesse of 12.1. The linewidth matches with the OR signal measured from the same device and laser location, with the lineshape plotted in the same figure (blue).

We highlight that in a Fabry–Pérot optical cavity, the combination of multi-pass interaction and polarization-intensity conversion leads to an enhancement of the MO effect. This is mainly because during laser reflection, both the light wavevector and the chirality will be reversed, leading to the same Faraday rotation direction by the dynamic magnetization component rather than canceling out. The enhancement is proportional to the total number of light reflection. Therefore, a weak microwave drive can still yield a large total Faraday rotation due to cavity enhancement. However, we note that the total number of reflection is related to the finesse of the OR instead of the quality factor. To further improve the finesse, one can use distributed Bragg reflectors which are dielectric multilayers and can create high reflectivity with low loss \cite{haigh2020subpicoliter,WangNC23}.

In addition, We observe that the OD-FMR peak is shifted towards a lower wavelength relative to the OR peak, with a wavelength difference of 0.017 nm. The results indicate that the OR and OD-FMR measurements probe different optical polarization components, which experience different resonance wavelengths because of birefringence in the YIG film. The OR signal is measured for the incident polarization defined by the polarizer before the laser enters the sample. The OD-FMR signal is primarily associated with the polarization component orthogonal to the incident polarization, which can exhibit a different resonance wavelength in the presence of birefringence.

\subsection{OD-FMR signals at different frequencies}

\begin{figure*}[htb]
 \centering
 \includegraphics[width=6.5  in]{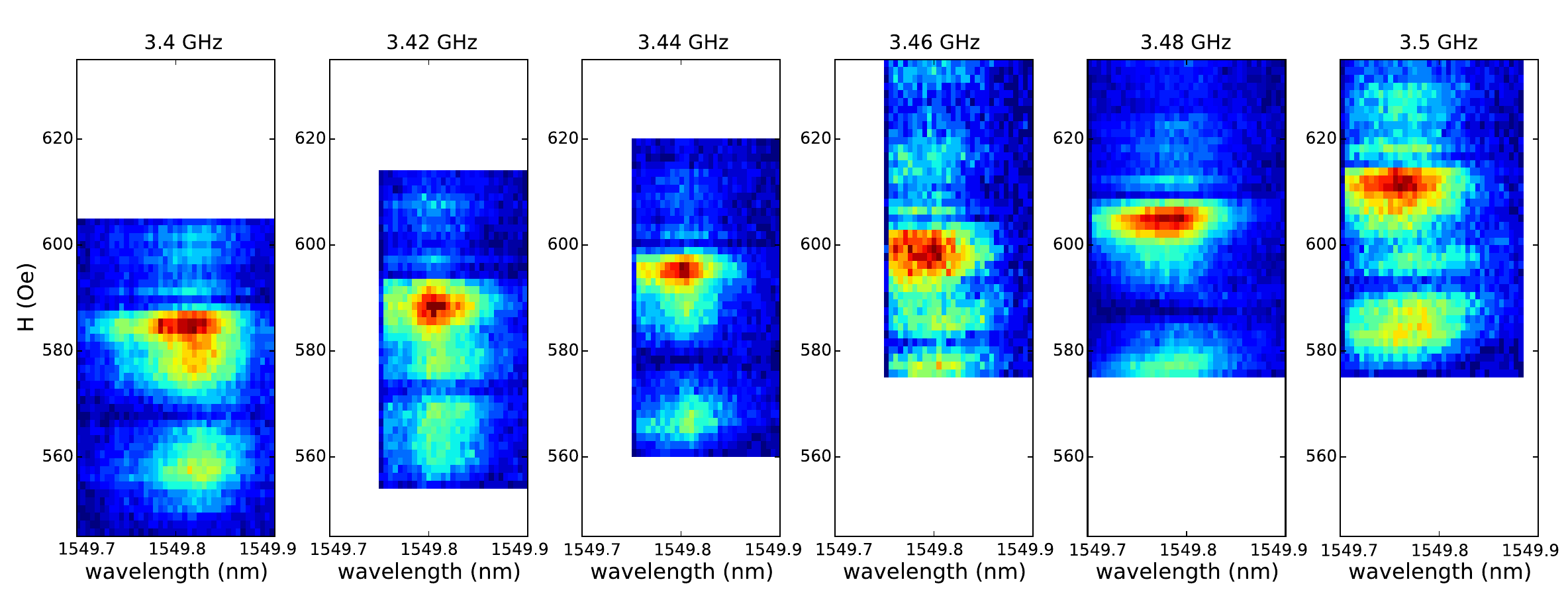}
 \caption{OD-FMR signals of the Au(25 nm)/Ti/YIG/GGG/Ti/Au(25 nm) Fabry–Pérot cavity at various microwave frequencies, $f_\textrm{d}$ from 3.4 to 3.5 GHz.}
 \label{Fig_FMR}
\end{figure*}

In Fig. \ref{Fig_FMR}, we show the evolution of the OD-FMR spectra for a selected optical resonance mode at different microwave drive frequencies. As $f_\textrm{d}$ increases from 3.4 to 3.5 GHz, the Kittel magnon mode of the YIG film, identified by the strongest signal, shifts linearly with frequency, confirming its tunability through the external magnetic field. From 3.4 to 3.5 GHz, the Kittel magnon mode of the YIG film, represented by the strongest spot, shows a linear evolution with $f_\textrm{d}$, confirming its frequency tunability with magnetic field. This behavior is consistent with previously reported measurements of magneto-optical signals in a YIG-flake-based Fabry–Pérot optical cavity \cite{haigh2020subpicoliter}. Here, we additionally resolve the detailed evolution of the signal as a function of optical wavelength.

As shown in Fig. \ref{Fig_FMR}, the Kittel mode shifts by 27 Oe as the microwave frequency increases from 3.4 to 3.5 GHz, corresponding to a tuning rate of approximately 3.7 MHz/Oe. This value exceeds the gyromagnetic ratio, $\gamma = 2.8$ MHz/Oe, owing to the contribution of the in-plane demagnetizing field (shape anisotropy). Using the Kittel equation for an in-plane magnetized thin film, $f=\gamma\sqrt{H(H+M_s)}$ where $M_s=1750$ Oe is the saturation magnetization of YIG, the frequency tuning rate is given by $\partial f/\partial H=\gamma(1+M_s/2H)/\sqrt{1+M_s/H}$. At $H\sim 600$ Oe, one obtains $\partial f/\partial H=3.5$ MHz/Oe, in reasonable agreement with the experimental value.

\subsection{Birefringence in optical resonance}

\begin{figure}[htb]
 \centering
 \includegraphics[width=3.0 in]{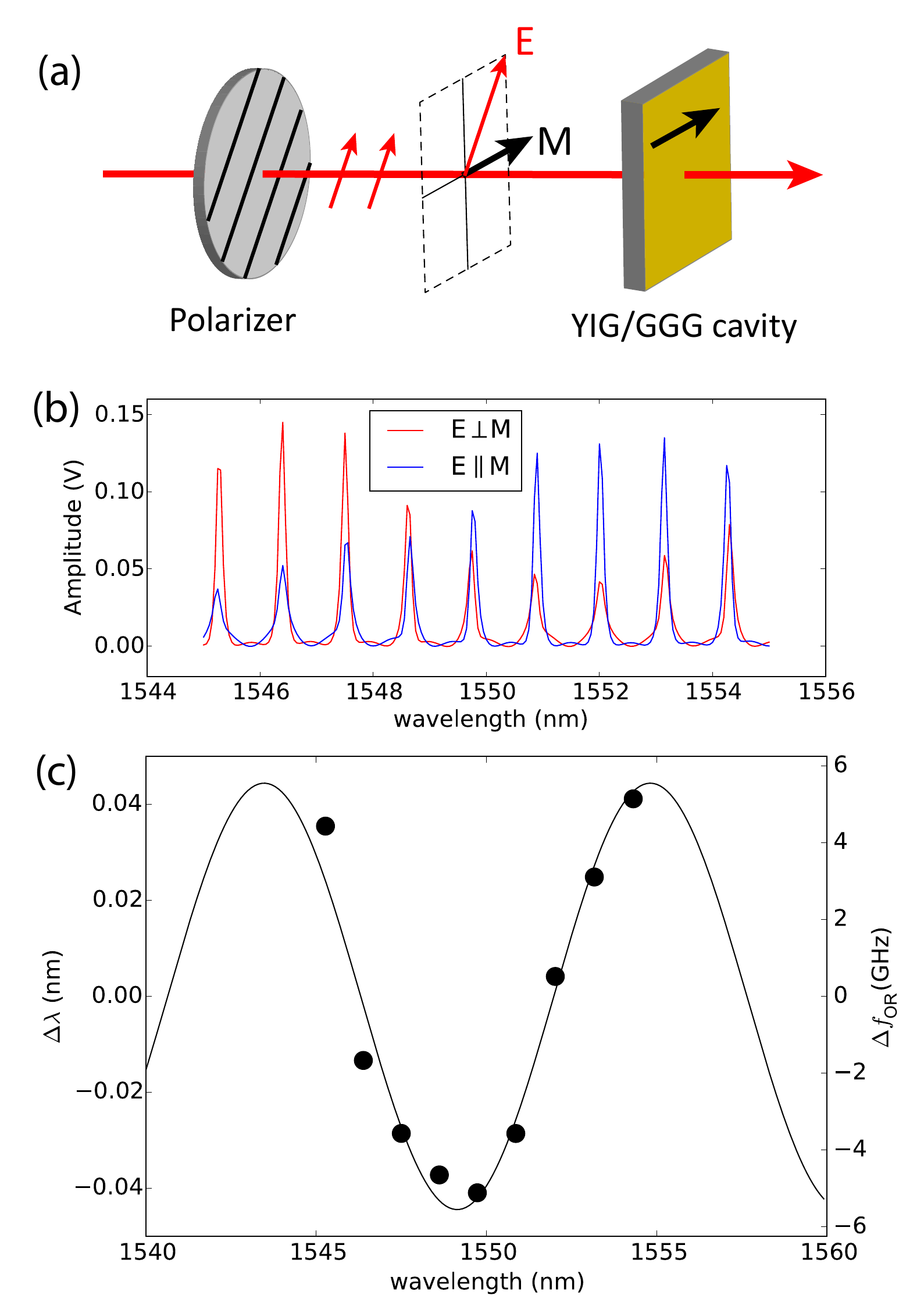}
 \caption{(a) Schematic of polarization-dependent OR measurements. (b) Comparison of TE ($E\perp M$) and TM ($E\parallel M$) modes in a certain optical wavelength range, showing oscillating amplitude and peak alternation. (c) Extracted $\Delta \lambda$ and $\Delta f_\mathrm{OR}=\Delta \lambda\cdot c/\lambda^2$ between the TE and TM modes as a function of resonance wavelength, with calculated frequency difference . The black curve is a fit to the sinusoidal function.}
 \label{Fig_polarization}
\end{figure}

Lastly, we report an interesting observation of polarization-dependent resonance birefringence in the OR measurements. As illustrated in Fig. \ref{Fig_polarization}(a), we measure the OR spectra for two orthogonal polarization orientations with respect to the in-plane magnetization, i.e. $E\parallel M$ and $E\perp M$. Fig. \ref{Fig_polarization}(b) compares the evolution of the OR peaks for these two polarization configurations. Two features are observed. First, the transmission resonance amplitude varies periodically from strong to weak for both polarizations. Second, the relative resonance positions also shift periodically, showing a birefringence behavior. As shown in Fig. \ref{Fig_polarization}(c), the wavelength difference between the two polarization-dependent resonance peaks, $\Delta\lambda$, follows a sinusoidal dependence on wavelength between +0.04 and -0.04 nm, with a wavelength period of approximately 12 nm. This corresponds to a maximum frequency difference of $\Delta f_\mathrm{OR}\approx 5$ GHz. The resonance wavelength difference between the two orthogonal polarization also explains the offset between the OR and OD-FMR peaks observed in Fig. \ref{Fig_OR}(c). The wavelength difference extracted from Fig. \ref{Fig_OR}(c) falls within the range of values observed in Fig. \ref{Fig_polarization}(c).

The observed wavelength-dependent $\Delta f_\mathrm{OR}$ is particularly interesting for magneto-optical microwave-to-optical transduction. Coherent transduction typically requires a triple resonance condition in which the two orthogonal optical polarization modes have distinct resonance frequencies, $f_\mathrm{OR1}$ and $f_\mathrm{OR2}$, whose difference matches the magnon frequency $f_m$. This condition maximizes the efficiency of the three-wave mixing process: $\Delta f_\mathrm{OR}=f_\mathrm{OR1}-f_\mathrm{OR2}=f_m$. Similar frequency offsets between transverse-electric (TE) and transverse-magnetic (TM) optical modes have been reported in other cavity optomagnonic systems, such as whispering gallery mode in YIG spheres \cite{zhang2016optomagnonic} and waveguide modes in YIG thin-film optical waveguides \cite{zhu2020waveguide}. In YIG spheres\cite{zhang2016optomagnonic}, the TE and TM modes have FSRs of $\sim 1$ nm and a difference of 0.03 nm primarily arising from the resonator geometry. Consequently, achieving a suitable $\Delta f_\mathrm{OR}$ for matching the magnon frequency requires scanning the laser wavelength over a range of approximately 30 nm, while much of this range produces a frequency difference that is too large for microwave-frequency operation. In YIG optical waveguides\cite{zhu2020waveguide}, the geometry-induced FSR difference is even smaller, resulting in a relatively weak tuning rate of 0.15 GHz/nm. In our system, $\Delta f_\mathrm{OR}$ can be tuned from approximately +5 to -5 GHz over a wavelength range of only 5 nm, corresponding to a tuning rate of approximately 2 GHz/nm. We also note a previously reported free-space Fabry–Pérot cavity approach \cite{WuLPR24}, in which $\Delta f_\mathrm{OR}$ is directly determined by the FSR of the long optical cavity. Although this approach offers mechanical tunability of $\Delta f_\mathrm{OR}$, the long cavity length results in a relatively small overlap between the optical mode and the magnetic material, potentially limiting the optomagnonic coupling efficiency. Our observation provides an alternative approach to tuning $\Delta f_\mathrm{OR}$ and could enable an extended bandwidth for microwave-to-optical transduction.

The origin of polarization-induced alternating $\Delta f_\mathrm{OR}$ may involve several mechanisms associated with birefringence in optical waveguides and resonators \cite{CarriereIEEE04,YeJLT05,Mandridis10}. A commonly considered source of birefringence in YIG is the Cotton–Mouton effect. However, in our sample, the YIG film accounts for only approximately 2\% of the total effective optical cavity thickness. Consequently, the resulting FSR difference associated with the YIG birefringence is expected to be in the order of megahertz and is therefore negligible compared with the observed gigahertz-scale frequency difference \cite{haigh2020subpicoliter,Pisarev71}. Other mechanisms, such as strain-induced birefringence or wavelength-dependent material dispersion, also do not readily explain the large observed tuning rate. Possible explanations include etalon effects due to multiple reflections at the YIG/GGG interface, or optical Vernier pattern due to small birefringence these two effects may also contribute to the relatively low finesse of the Fabry–Pérot cavity. We note that polarization-dependent birefringence is commonly observed in YIG-based magneto-optical systems, although its underlying physical origin still requires further investigation.

\section{Conclusion}

We demonstrate cavity-enhanced magneto-optical light modulation using microwave magnon dynamics in YIG film-based planar Fabry-Pérot optical cavity with Au mirrors. The two sides of the thin film samples provide natural surfaces for growing mirrors and building Fabry-Pérot cavities, which can confine optical lights for cavity-enhanced magneto-optical interactions, as evidenced by the optically-detected ferromagnetic resonance signals. In addition, the optical cavity shows polarization-dependent birefringence, which is responsible for the frequency drift between optical resonance and optical-driven ferromagnetic resonance signals. Our work introduces a simple planar cavity systems based on YIG films, with tunable polarization-dependent birefringence for controlling TE and TM resonance difference. The results bring new opportunities for exploring cavity optomagnonics with YIG thin films and for realizing tunable MO microwave-to-optical transduction.

\section*{Acknowledgment}

The work was primarily supported by the U.S. Department of Energy (DOE), Office of Science, Basic Energy Sciences under Award Number DE-SC0022060. The optical spectroscopy measurement at UNC-CH was supported by Office of Science, Basic Energy Sciences under Award Number DE-SC0026305.


%

\end{document}